\documentclass[12pt,journal,onecolumn]{IEEEtran}
\usepackage{amsthm}
\usepackage{arydshln}
\usepackage{amssymb}
\usepackage{amsmath}
\usepackage{xcolor}
\usepackage{longtable}
\usepackage[T1]{fontenc}
\usepackage{booktabs}
\usepackage{enumitem}
\usepackage{float}
\usepackage{url}
\newtheorem{theorem}{Theorem}[section]
\newtheorem{lemma}[theorem]{Lemma}
\newtheorem{proposition}[theorem]{Proposition}
\newtheorem{corollary}[theorem]{Corollary}

\allowdisplaybreaks

\usepackage[para]{threeparttable}

\newtheorem{remark}[theorem]{Remark}

\newcommand{\tr}{{\mathrm{Tr}}}

\newcommand{\F}{{\mathbb{F}}}
\newcommand{\Z}{\mathbb{{Z}}}

\newcommand{\C}{{\mathcal{C}}}

\usepackage{lineno}
\usepackage{blindtext}
 \usepackage{graphicx}
\allowdisplaybreaks[4]

\makeatletter

\newcommand{\Rmnum}[1]{\expandafter\@slowromancap\romannumeral #1@}
\makeatother

\ifCLASSINFOpdf

\else

\fi

\renewcommand{\tr}{\operatorname{tr}}
\newcommand{\cl}{\operatorname{cl}}
\newcommand{\Def}{\operatorname{Def}}

\begin{document}
%
\title{Characterization of Galois Self-Orthogonal BCH Codes and Solutions to Two Open Problems}

\author{Chenkun Xie, Ziling Heng \thanks{C. Xie and Z. Heng are with the School of Science, Chang'an University, Xi'an 710064, China (email: 13095999956@163.com, zilingheng@chd.edu.cn). }}

\date{\today}
\maketitle

\begin{abstract}
In this paper, we extend the study of Euclidean and Hermitian self-orthogonal Bose--Chaudhuri--Hocquenghem (BCH) codes to the \(\ell\)-Galois setting. We establish a sufficient and necessary condition to BCH \(\ell\)-Galois self-orthogonality. Applying this criterion, we construct two families of primitive \(\ell\)-Galois self-orthogonal BCH codes, determine their dimensions, and obtain BCH lower bounds on their minimum distances. Several BCH codes in these families are optimal or have best known parameters. We also resolve two research problems posed by Dong, Li, and Qian: we determine the explicit dimension of a family of primitive Euclidean self-orthogonal BCH codes, and we characterize projective Hermitian self-orthogonal BCH codes under certain conditions.
\end{abstract}


%
\IEEEpeerreviewmaketitle

\section{Introduction}

Let \(q=p^s\) be a prime power, where \(p\) is prime and \(s\ge1\).
An \([n,k,d]\) linear code \(\C\) over \(\F_q\) is a \(k\)-dimensional
subspace of \(\F_q^n\) with minimum Hamming distance \(d\).
For an integer \(0\le\ell<s\), the \(\ell\)-Galois inner product
and the corresponding dual code are defined by
\[
 \langle x,y\rangle_\ell=\sum_{i=0}^{n-1}x_i y_i^{p^\ell},
 \qquad
 \C^{\perp_\ell}=\{y\in\F_q^n:\langle x,y\rangle_\ell=0
 \text{ for all }x\in \C\}.
\]
If \(\C\subseteq \C^{\perp_\ell}\), then \(\C\) is called an
\(\ell\)-Galois self-orthogonal code. The \(\ell\)-Galois inner
products were introduced by Fan and Zhang \cite{fan2017} and
generalize the Euclidean and Hermitian inner products. The cases \(\ell=0\) and
\(\ell=s/2\) (when \(s\) is even) are precisely the Euclidean and
Hermitian cases, whose duals are denoted by \(\C^{\perp_E}\) and
\(\C^{\perp_H}\), respectively.

A linear code is cyclic if it is invariant under cyclic rotations of coordinates.
By representing its codewords as polynomials, a cyclic code of
length \(n\) over \(\F_q\) can be identified with an ideal of
\(\F_q[X]/(X^n-1)\). Let \(\Z\) denote the set of integers.
When \(\gcd(n,q)=1\), fix a primitive \(n\)-th root of unity
\(\beta\) in an extension of \(\F_q\). For integers \(b\in\Z\)
and \(2\le\delta\le n\), let \(\C(q,n,\delta,b)\) denote the
cyclic code whose generator polynomial is the least common multiple
of the minimal polynomials over \(\F_q\) of
\(\beta^b,\beta^{b+1},\ldots,\beta^{b+\delta-2}\).
It is called a BCH code with designed distance \(\delta\) with respect
to \(\beta\). The case \(b=1\) is called a narrow-sense BCH code. For a positive integer \(m\), the cases \(n=q^m-1\) and
\(n=(q^m-1)/(q-1)\) are referred to as primitive and projective
BCH codes, respectively, whenever \(n\ge2\).

BCH codes have efficient algebraic encoding and decoding procedures,
and the BCH bound provides a lower bound on their minimum distances.
Nevertheless, determining their exact parameters remains challenging.
For results on the dimensions and minimum distances of BCH codes,
we refer to
\cite{charpin1998,dingduzhou2015,ding2015,li2017,sli2017,liu2019,noguchi2021,ding2024}
and the references therein.

Self-orthogonal codes are of particular interest because of their
applications to lattices and quantum error-correcting codes
\cite{calderbank1998,wan1998}. Aly et al. \cite{aly2007} established
criteria for dual-containing BCH codes. Further results on their
maximum designed distances were obtained for primitive and
nonprimitive lengths in \cite{shi2019,li2024}. Quantum BCH codes with
maximum designed distance and quantum MDS codes from BCH constacyclic
codes were constructed in \cite{huang2022,hu2018}. Constructions of
self-orthogonal and self-dual codes were investigated using BCH hulls, \(p\)-divisible
codes and cyclic defining sets \cite{du2020,liheng2024}. In addition,
self-orthogonal codes were used to construct LCD codes and almost
optimally extendable codes \cite{wang2024lcd}. Constructions and
characterizations of \(\ell\)-Galois self-orthogonal constacyclic codes
were developed in \cite{fu2022}. Galois self-orthogonal codes and
Galois hulls have been used to construct entanglement-assisted quantum
error-correcting codes \cite{fu2022,liuYuHu2019,cao2021}. MDS codes
with prescribed \(\ell\)-Galois hull dimensions were further studied in
\cite{qian2024}.

Recently, Dong, Li, and Qian \cite{dong2026} characterized primitive
and projective Euclidean self-orthogonal BCH codes and established
criteria for primitive Hermitian self-orthogonal BCH codes. They
also obtained characterizations of projective Hermitian
self-orthogonal BCH codes in certain cases. Their results motivate
the present work in two respects.

First, Euclidean and Hermitian self-orthogonality are special cases
of Galois self-orthogonality. It is therefore natural to extend the
characterizations of self-orthogonal BCH codes to arbitrary
\(\ell\). For a general Galois inner product, the multiplier induced
by duality need not be an involution on the cyclotomic cosets.
Consequently, the disjoint pairing of cosets available in the two
classical cases need not persist. We seek a unified condition that determines
\(\ell\)-Galois self-orthogonality in terms of defining sets and
designed distances, without restricting the length to the primitive
or projective case.

Second, Dong, Li, and Qian \cite{dong2026} posed two questions about BCH codes. For \(p=2\) and odd \(m\ge3\), their Theorem~2 shows that the
primitive BCH code \(\C(q,q^m-1,\delta,0)\) is Euclidean
self-orthogonal if and only if \(\delta\ge\Delta_1+2\), where
\begin{equation}\label{eq:Delta1-original}
 \Delta_1=\frac{(q^2-2)(q^m-1)-2}{2q(q+1)}.
\end{equation}
At this minimum designed distance, the code has the largest dimension among the
Euclidean self-orthogonal BCH codes with the same length and \(b=0\),
since the defining set grows with the designed distance.
Their first question asks for this dimension in general. For the Hermitian case, put \(Q=q^2\) and
\(n=(Q^m-1)/(Q-1)\). Theorems~9 and~10 of \cite{dong2026}
characterize the projective Hermitian self-orthogonal BCH codes at
\(b=0\) and at \(-n+2\le b\le-\Delta_4\), respectively,
where \(\Delta_4\) is the largest \(Q\)-cyclotomic coset leader
\(a\) that does not exceed the coset leader of \(-qa\) modulo
\(n\). The endpoint conditions do not determine the minimum designed
distance required for intermediate values of \(b\). We state the two research problems of \cite{dong2026} below,
using \(b\) as the starting exponent in the second problem.

\begin{enumerate}[label=(\roman*)]
 \item \textbf{Research Problem 1.} Determine the dimension of the
 primitive Euclidean self-orthogonal BCH code
 \(\C(q,q^m-1,\Delta_1+2,0)\) for \(p=2\) and odd \(m\ge3\).
 \item \textbf{Research Problem 2.} Characterize the Hermitian
 self-orthogonality of the projective BCH code \(\C(Q,n,\delta,b)\)
 for \(Q=q^2\), \(n=(Q^m-1)/(Q-1)\), \(m\ge2\), and \(-\Delta_4<b<0\).
\end{enumerate}

The main objective of this paper is to characterize
\(\ell\)-Galois self-orthogonal BCH codes and solve the two research
problems above. Our main results are summarized as follows.

\begin{enumerate}[label=(\arabic*)]
 \item We derive a defining-set criterion for
 \(\ell\)-Galois self-orthogonal cyclic codes in
 Proposition~\ref{prop:dual-set}, and establish a
 necessary and sufficient condition on the designed distance of BCH
 codes with arbitrary \(b\) and lengths coprime to \(q\). These results extend the Euclidean and
 Hermitian characterizations to the general Galois setting.
 
 \item Using the general criterion, we derive two explicit families of
 primitive \(\ell\)-Galois self-orthogonal BCH codes with \(b=-\kappa\).
 Theorems~\ref{thm:primitive-Galois-parameters} and
 \ref{thm:primitive-Hermitian-Galois-parameters} specify the admissible
 ranges of \(\eta\) and \(\kappa\), determine the dimensions, and provide
 BCH lower bounds on the minimum distances. At \(\kappa=q-\eta-1\),
 the second bound improves on the designed distance by \(\eta+1\).
 The two families include the nonzero codes in
 \cite[Theorems~4 and~8]{dong2026} within the admissible range of
 designed distances.
 
 \item We solve Research Problem~1 by analyzing cyclic digit
 rotations and circular block decompositions. Theorem~\ref{thm:all-period}
 gives a matrix-trace formula for the dimension, and
 Theorem~\ref{thm:spectral-dimension} gives an explicit expression
 in terms of the roots of a cubic polynomial.
 Corollary~\ref{cor:fixed-recurrence} provides a third-order
 recurrence for the dimension.
 
 \item We solve Research Problem~2 in
 Theorem~\ref{thm:projective-extrema} by establishing a necessary
 and sufficient condition in terms of the extrema of Hermitian
 cyclotomic orbits. The criterion applies for every integer \(b\) and to
 arbitrary lengths coprime to \(q\).
 Theorem~\ref{thm:divisible-staircase} and
 Corollary~\ref{cor:general-length-floor} give explicit conditions
 on the designed distance when \(q+1\) divides the length, and
 Theorem~\ref{thm:deep-anchors} gives bounds and further exact cases
 for general lengths.
\end{enumerate}

The rest of the paper is organized as follows.
Section~\ref{sec:prelim} reviews notation and basic properties of
cyclic codes. Section~\ref{sec:galois} establishes the general
Galois self-orthogonality criteria and derives two explicit families
of primitive \(\ell\)-Galois self-orthogonal BCH codes.
Sections~\ref{sec:primitive} and~\ref{sec:projective} solve Research
Problems~1 and~2, respectively. Section~\ref{sec:conclusion} concludes
the paper and provides examples of self-orthogonal BCH codes.

\section{Preliminaries}\label{sec:prelim}

We first summarize the notation used throughout the paper.
\begin{itemize}[leftmargin=*,itemsep=0pt,topsep=3pt]
 \item \(q=p^s\): a prime power, where \(p\) is prime and \(s\ge1\).
 \item \(\F_q\): the finite field with \(q\) elements.
 \item \(\Z\), \(\Z_n\): the integers and the ring of integers modulo \(n\), respectively, with \(\Z_n\) represented by \(\{0,1,\ldots,n-1\}\).
 \item \([n,k,d]\): the parameters of a linear code of length \(n\), dimension \(k\), and minimum Hamming distance \(d\).
 \item \(|S|\): the cardinality of a finite set \(S\).
 \item \(\dot\cup\): disjoint union.
 \item \(\lfloor x\rfloor\), \(\lceil x\rceil\): the floor and ceiling of a real number \(x\), respectively.
\end{itemize}

We use the standard correspondence between cyclic codes, their defining
sets, and cyclotomic cosets. See \cite{macwilliams,lidl}.

Unless otherwise stated, \(q\) is the code alphabet size and \(\gcd(n,q)=1\).
Let \(\C\) be a cyclic code of length \(n\) over \(\F_q\) with monic generator
polynomial \(g(x)\mid x^n-1\), and use the primitive \(n\)-th root of unity \(\beta\)
fixed above. The defining set of \(\C\) is
\[
  \begin{aligned}
    \Def(\C)&=\{j\in\Z_n:g(\beta^j)=0\}\\
           &=\{j\in\Z_n:c(\beta^j)=0\text{ for all }c(x)\in \C\},
  \end{aligned}
\]
where a codeword \(c=(c_0,\ldots,c_{n-1})\) is identified with
\(c(x)=\sum_{i=0}^{n-1}c_ix^i\). The second equality follows since
\(g(x)\) generates \(\C\). For cyclic codes \(\C_1,\C_2\) of the same
length over \(\F_q\), with defining sets relative to the same \(\beta\),
we have
\[
  \dim \C=n-|\Def(\C)|,
  \qquad
  \C_1\subseteq \C_2\iff\Def(\C_2)\subseteq\Def(\C_1).
\]

The self-orthogonality criteria also allow the zero code.
We state minimum distances only for codes of positive dimension.

For \(a\in\Z_n\), the
\(q\)-cyclotomic coset of \(a\) modulo \(n\) is
\[
  C_a=\{aq^j\bmod n:j\ge0\}.
\]
Let
\[
  \cl(a)=\min C_a
\]
be its coset leader, with \(C_a=C_{a\bmod n}\) for an arbitrary integer \(a\).  Let \(\mathcal Q\) be the set of
\(q\)-cyclotomic cosets modulo \(n\). The alphabet size and length are implicit.
The distinct cosets partition \(\Z_n\).
For integers \(b\le c\), put
\[
  T(b,c)=\bigcup_{i=b}^{c}C_i,
\]
with indices understood modulo \(n\).  Thus the BCH code
\(\C(q,n,\delta,b)\) has defining set
\[
  T(b,b+\delta-2).
\]

For integers \(b\le c\), define the cyclic interval
\begin{equation*}
  J(b,c)=\{b,b+1,\ldots,c\}\pmod n.
\end{equation*}
Both \(J(b,c)\) and \(T(b,c)\) use inclusive endpoints. Moreover, \(T(b,c)\) is the cyclotomic closure of \(J(b,c)\). Following \cite{dong2026}, for a set \(S\subseteq\Z_n\) and an integer \(a\), write
\[
 S^a=\{ai\bmod n:i\in S\}.
\]
If \(H\in\mathcal Q\) and \(\gcd(a,n)=1\), then \(H^a\) is again a
\(q\)-cyclotomic coset. In particular, \(H^q=H\). The superscript
on a subset of \(\Z_n\) always denotes the multiplier action.
For a cyclic code \(\C\) with defining set \(T=\Def(\C)\), the standard
Euclidean dual defining-set identity (see \cite{macwilliams}) is
\[
 \Def(\C^{\perp_E})=\Z_n\setminus T^{-1}.
\]
Indeed, the generator polynomial of the Euclidean dual is the monic
reciprocal of the check polynomial \((x^n-1)/g(x)\). Taking its roots
complements the defining set and negates the exponents.

\section{General criteria for Galois self-orthogonality}
\label{sec:galois}

For \(0\le\ell<s\), let \(x=(x_0,\ldots,x_{n-1})\) and
\(y=(y_0,\ldots,y_{n-1})\) be vectors in \(\F_q^n\).  The
\(\ell\)-Galois form on \(\F_q^n\) is
\begin{equation*}
  \langle x,y\rangle_\ell
  =\sum_{i=0}^{n-1}x_i y_i^{p^\ell}.
\end{equation*}
The corresponding \(\ell\)-Galois dual of a linear code \(\C\) is
\[
  \C^{\perp_\ell}=\{y\in\F_q^n:
  \langle x,y\rangle_\ell=0\ \text{for all }x\in \C\}.
\]
The code \(\C\) is \(\ell\)-Galois self-orthogonal if
\(\C\subseteq \C^{\perp_\ell}\). Throughout the general Galois setting, put
\(\tau=p^{s-\ell}\). The Galois form reduces to the Euclidean form for
\(\ell=0\). For \(s\) even and
\(\ell=s/2\) it is the Hermitian form on \(\F_{q}^n\).  Galois
forms and their applications to constacyclic codes were studied in
\cite{fan2017,fu2022}. Related hull constructions appear in \cite{qian2024}.
\subsection{The Characterization of $l$-Galois Self-Orthogonal BCH}
\begin{proposition}\label{prop:dual-set}
Let \(\gcd(n,q)=1\), let \(\C\) be a cyclic code of length \(n\) over
\(\F_q\), and let \(T\) be its defining set. The \(\ell\)-Galois dual
\(\C^{\perp_\ell}\) has defining set \(\Z_n\setminus T^{-\tau}\).
Consequently,
\begin{equation}\label{eq:galois-criterion}
  \C\subseteq \C^{\perp_\ell}
  \quad\Longleftrightarrow\quad
  T\cup T^{-\tau}=\Z_n.
\end{equation}
\end{proposition}

\begin{proof}
Since \((a^\tau)^{p^\ell}=a\) for all \(a\in\F_q\), the definition
of the Galois dual gives
\[
 \C^{\perp_\ell}
 =\{(y_0^\tau,\ldots,y_{n-1}^\tau):
     y=(y_0,\ldots,y_{n-1})\in \C^{\perp_E}\}.
\]
The coordinatewise power map commutes with cyclic rotations of coordinates, so
\(\C^{\perp_\ell}\) is cyclic. For each \(j\in\Z_n\) and
\(y\in \C^{\perp_E}\),
\[
 \sum_{i=0}^{n-1}y_i^\tau\beta^{ij\tau}
 =\left(\sum_{i=0}^{n-1}y_i\beta^{ij}\right)^\tau.
\]
By injectivity of the Frobenius map and the definition of the defining
set, together with the fact that the vectors \((y_0^\tau,\ldots,y_{n-1}^\tau)\)
range over \(\C^{\perp_\ell}\) as \(y\) ranges over \(\C^{\perp_E}\),
\[
 j\in\Def(\C^{\perp_E})
 \iff j\tau\bmod n\in\Def(\C^{\perp_\ell}).
\]
Since \(\gcd(n,\tau)=1\), multiplication by \(\tau\) permutes \(\Z_n\). Thus
\[
 \Def(\C^{\perp_\ell})
 =\Def(\C^{\perp_E})^\tau
 =\bigl(\Z_n\setminus T^{-1}\bigr)^\tau
 =\Z_n\setminus T^{-\tau}.
\]
Hence
\[
 \C\subseteq \C^{\perp_\ell}
 \iff \Z_n\setminus T^{-\tau}\subseteq T
 \iff T\cup T^{-\tau}=\Z_n.
\]
\end{proof}
Proposition~\ref{prop:dual-set} can be viewed as a 
corollary of Theorem~2.1 and Corollary~3.2 in \cite{fu2022}.
\begin{corollary}
For \(\ell=0\), \eqref{eq:galois-criterion} is the Euclidean criterion
\(T\cup T^{-1}=\Z_n\).  If \(q=r^2\) and \(\ell=s/2\), it is the Hermitian
criterion \(T\cup T^{-r}=\Z_n\).
\end{corollary}

For an integer \(b\), write \((i-b)\bmod n\) for the least
nonnegative residue of \(i-b\). Define
\begin{equation}\label{eq:min-designed-distance}
 \delta_{\min}(b)=2+
 \max_{H\in\mathcal Q}\min_{i\in H\cup H^{-p^\ell}}
 ((i-b)\bmod n).
\end{equation}
The dependence of \(\delta_{\min}(b)\) on \(n,q,\ell\) is implicit. The following theorem characterizes Galois self-orthogonal BCH codes
in terms of their designed distances. When the condition is attainable,
\(\delta_{\min}(b)\) is the minimum designed distance for self-orthogonality.
Otherwise it equals \(n+1\).

\begin{theorem}
Let \(\gcd(n,q)=1\), \(0\le\ell<s\), and \(2\le\delta\le n\).
For every integer \(b\),
\[
 \C(q,n,\delta,b)\subseteq \C(q,n,\delta,b)^{\perp_\ell}
 \quad\Longleftrightarrow\quad \delta\ge\delta_{\min}(b).
\]
\end{theorem}
\begin{proof}
Let \(T=T(b,b+\delta-2)\) be the defining set of \(\C(q,n,\delta,b)\).
By Proposition~\ref{prop:dual-set},
\[
 \C(q,n,\delta,b)\subseteq \C(q,n,\delta,b)^{\perp_\ell}
 \iff T\cup T^{-\tau}=\Z_n.
\]
For every \(H\in\mathcal Q\), both \(T\) and \(T^{-\tau}\) are unions
of \(q\)-cyclotomic cosets. Moreover,
\[
 H\subseteq T^{-\tau}\iff H^{-p^\ell}\subseteq T,
\]
because multiplication by \(-p^\ell\) is a permutation of \(\Z_n\)
and \((T^{-\tau})^{-p^\ell}=T^q=T\), using \(\tau p^\ell=q\).
As \(T\) is the union of the cosets meeting \(J(b,b+\delta-2)\),
\begin{align*}
 T\cup T^{-\tau}=\Z_n
 &\iff \text{for every }H\in\mathcal Q,\quad
       H\subseteq T\ \text{or}\ H^{-p^\ell}\subseteq T\\
 &\iff \text{for every }H\in\mathcal Q,\quad
       J(b,b+\delta-2)\cap(H\cup H^{-p^\ell})\ne\varnothing.
\end{align*}
For each \(i\in\Z_n\), since \(2\le\delta\le n\),
\[
 i\in J(b,b+\delta-2)\iff (i-b)\bmod n\le\delta-2.
\]
Consequently, the interval meets \(H\cup H^{-p^\ell}\) if and only if
\[
 \min_{i\in H\cup H^{-p^\ell}}((i-b)\bmod n)\le\delta-2.
\]
Requiring this inequality for every \(H\in\mathcal Q\) gives
\[
 \delta\ge 2+\max_{H\in\mathcal Q}
 \min_{i\in H\cup H^{-p^\ell}}((i-b)\bmod n)
 =\delta_{\min}(b),
\]
as desired. All residues lie between \(0\) and \(n-1\), so
\(2\le\delta_{\min}(b)\le n+1\). Equality at \(n+1\) means
that no admissible designed distance yields self-orthogonality.
\end{proof}

\begin{corollary}
Under the hypotheses above, at \(b=0\),
\[
 \delta_{\min}(0)=2+\max_{H\in\mathcal Q}
 \min\{\min H,\min H^{-p^\ell}\}.
\]
\end{corollary}
\begin{proof}
Set \(b=0\) in \eqref{eq:min-designed-distance}.
\end{proof}
\subsection{The parameters of two families of $l$-Galois self-orthogonal BCH codes}
\begin{theorem}\label{thm:primitive-Galois-parameters}
Let \(m\ge2\), \(0\le\ell<s\), and \(n=q^m-1\). Let \(\eta\) and
\(\kappa\) be integers satisfying
\[
 2\le\eta\le q-2,\qquad
 1\le q-\eta\le\left\lfloor\frac{q}{p^\ell+1}\right\rfloor,\qquad
 0\le\kappa\le q-\eta-1.
\]
Put \(b=-\kappa\) and \(\delta=\eta q^{m-1}+\kappa+1\). Then
\(\C(q,n,\delta,b)\) is \(\ell\)-Galois self-orthogonal and has
parameters
\[
 \left[
 q^m-1,\ (q-\eta)^m-1-\kappa m,\ 
 \ge\eta\frac{q^m-1}{q-1}+\kappa+1
 \right]_q.
\]
\end{theorem}

\begin{proof}
Put \(c=\eta q^{m-1}-1\), \(T_0=T(0,c)\), and
\(T=T(-\kappa,c)\). By Proposition~\ref{prop:dual-set}, it suffices
to prove \(T\cup T^{-\tau}=\Z_n\). Since \(T\supseteq T_0\), it is
enough to establish \(T_0\cup T_0^{-\tau}=\Z_n\). Because
\(T_0^q=T_0\), applying the multiplier \(-p^\ell\) transforms
this identity into
\[
 T_0\cup T_0^{-\tau}=\Z_n
 \iff T_0\cup T_0^{-p^\ell}=\Z_n.
\]
Moreover, \(T_0\) and \(T_0^{-\tau}\) are unions of
\(q\)-cyclotomic cosets, and
\(H\subseteq T_0^{-\tau}\iff H^{-p^\ell}\subseteq T_0\)
for every \(H\in\mathcal Q\), because
\((T_0^{-\tau})^{-p^\ell}=T_0^q=T_0\).
Thus it suffices to show that
\begin{equation}\label{eq:T0-coverage}
 T_0\cup T_0^{-p^\ell}=\Z_n,
\end{equation}
which is equivalent to proving that every \(H\in\mathcal Q\) satisfies
\begin{equation}\label{eq:T0-coset-dichotomy}
 H\subseteq T_0\quad\text{or}\quad H^{-p^\ell}\subseteq T_0.
\end{equation}
Fix \(H\in\mathcal Q\). If \(H\subseteq T_0\), the first alternative in
\eqref{eq:T0-coset-dichotomy} holds, and the proof for this \(H\) is
complete. Assume henceforth that \(H\not\subseteq T_0\). Choose \(x\in H\)
and write its \(m\)-digit \(q\)-adic
expansion as \(x=\sum_{j=0}^{m-1}x_jq^j\). If some \(x_j\le\eta-1\),
rotating that digit to the leading position would give a representative
of \(H\) not exceeding \(c\), contradicting \(H\not\subseteq T_0\). Hence
\(x_j\ge\eta\) for every \(j\).

Recall that \(\tau=p^{s-\ell}\) satisfies \(p^\ell\tau=q\). Write
\[
 x_j=a_j+\tau v_j,\qquad
 0\le a_j<\tau,\qquad 0\le v_j<p^\ell.
\]
The hypothesis \(q-\eta\le q/(p^\ell+1)\) implies
\(q-\eta<q/p^\ell=\tau\). From \(x_j\ge\eta\) we obtain
\[
 a_j=x_j-\tau v_j
 \ge\eta-\tau(p^\ell-1)
 =\tau-(q-\eta)
\]
and, using \(a_{j-1}\le\tau-1\),
\[
 v_{j-1}
 \ge\frac{\eta-(\tau-1)}{\tau}
 =p^\ell-1+\frac{1-(q-\eta)}{\tau}.
\]
Since \(1\le q-\eta<\tau\), the last fraction lies in \((-1,0]\),
and therefore \(v_{j-1}\ge p^\ell-1\). Thus \(v_j=p^\ell-1\) for all \(j\).

We now compute the \(q\)-adic digits of \(p^\ell x\bmod n\). Using
\(p^\ell x_j=p^\ell a_j+qv_j\) and \(q^m\equiv1\pmod n\), we obtain
\[
\begin{aligned}
 p^\ell x
 &=\sum_{j=0}^{m-1}(p^\ell a_j+qv_j)q^j\\
 &\equiv\sum_{j=0}^{m-1}p^\ell a_jq^j
        +\sum_{j=0}^{m-1}v_jq^{j+1}\\
 &\equiv\sum_{j=0}^{m-1}(p^\ell a_j+v_{j-1})q^j
 \pmod n,
\end{aligned}
\]
where the indices are read modulo \(m\), so \(v_{-1}=v_{m-1}\).
Moreover,
\[
 0\le p^\ell a_j+v_{j-1}
 \le p^\ell(\tau-1)+(p^\ell-1)=q-1.
\]
Thus there is no carry, and the \(j\)-th \(q\)-adic digit of
\(p^\ell x\bmod n\) is
\[
 y_j=p^\ell a_j+v_{j-1}.
\]
Since \(x\not\equiv0\pmod n\) and \(\gcd(p^\ell,n)=1\), the least
nonnegative residue \(r=p^\ell x\bmod n\) is nonzero. Therefore
\(-r\bmod n=n-r\). Writing \(r\) with digits \(y_j\) and using
\(n=(q-1)\cdots(q-1)_q\), we see that \(n-r\) has the
digitwise complement \(q-1-y_j\). Hence \(-p^\ell x\bmod n\)
has \(q\)-adic digits \(z_j=q-1-y_j\). Moreover,
\[
 y_j\ge p^\ell\bigl(\tau-(q-\eta)\bigr)+(p^\ell-1)
      =q-p^\ell(q-\eta)+p^\ell-1,
\]
so
\[
 z_j\le p^\ell(q-\eta-1)
      \le q-(q-\eta)-p^\ell
      =\eta-p^\ell
      \le\eta-1,
\]
where the second inequality follows from
\((p^\ell+1)(q-\eta)\le q\). The residue
\(-p^\ell x\bmod n\) has this \(m\)-digit expansion. Since
\(z_{m-1}\le\eta-1\) and \(z_j\le q-1\) for \(j<m-1\), we have
\[
\begin{aligned}
 -p^\ell x\bmod n
 &=\sum_{j=0}^{m-1}z_jq^j\\
 &\le(\eta-1)q^{m-1}+\sum_{j=0}^{m-2}(q-1)q^j\\
 &=(\eta-1)q^{m-1}+q^{m-1}-1\\
 &=\eta q^{m-1}-1=c.
\end{aligned}
\]
Thus \(-p^\ell x\bmod n\le c\), which gives
\(H^{-p^\ell}\subseteq T_0\). Thus the second alternative in
\eqref{eq:T0-coset-dichotomy} holds whenever the first one fails.
Since \(H\in\mathcal Q\) was arbitrary, the coset dichotomy holds,
which proves \eqref{eq:T0-coverage}.

By \(b=-\kappa\) and
\(b+\delta-2=\eta q^{m-1}-1=c\), we have
\[
 T=T_0\cup\bigcup_{u=1}^{\kappa}C_{n-u},
\]
where the union is empty when \(\kappa=0\). Since \(T\supseteq T_0\),
equation \(\eqref{eq:T0-coverage}\) and the displayed equivalence give
\(T_0\cup T_0^{-\tau}=\Z_n\), and hence
\(T\cup T^{-\tau}=\Z_n\). By Proposition~\ref{prop:dual-set},
\(\C(q,n,\delta,b)\) is \(\ell\)-Galois self-orthogonal.

It remains to determine the parameters. A residue is outside \(T_0\)
precisely when it is represented by a tuple in
\(\{\eta,\ldots,q-1\}^m\) other than the all-\((q-1)\) tuple,
which represents \(0\bmod n\). Hence
\(\Z_n\setminus T_0\)
has cardinality \((q-\eta)^m-1\). For each
\(1\le u\le\kappa\le q-\eta-1\),
\[
 n-u=(q-1,\ldots,q-1,q-1-u)_q,
\]
and \(q-1-u\ge\eta\). Each \(C_{n-u}\) lies entirely outside
\(T_0\), has exactly \(m\) elements because it contains a unique
digit different from \(q-1\), and these cosets are pairwise disjoint
for different \(u\). Therefore
\[
 \dim\C(q,n,\delta,b)
 =n-|T|
 =(q-\eta)^m-1-\kappa m,
\]
which is positive since \(m\ge2\), \(q-\eta\ge2\), and
\((q-\eta)^m\ge1+m(q-\eta-1)+(q-\eta-1)^2\).

Finally, let \(F=(q^m-1)/(q-1)\). Every integer \(i\) with
\(0\le i\le\eta F-1\) has a \(q\)-adic digit at most \(\eta-1\),
because \(\eta F=(\eta,\ldots,\eta)_q\) is the smallest integer whose
\(q\)-adic digits are all at least \(\eta\). Rotating such a digit to
the leading position shows that \(i\in T_0\). Thus
\(\{0,1,\ldots,\eta F-1\}\subseteq T_0\). In addition, \(T\) contains
\(n-\kappa,\ldots,n-1\) directly. Hence \(T\) contains the cyclic
interval
\[
 -\kappa,-\kappa+1,\ldots,\eta F-1\pmod n,
\]
which has \(\eta F+\kappa\) consecutive elements and is shorter than \(n\)
under the stated bounds. The BCH bound
therefore yields
\(
d\bigl(\C(q,n,\delta,b)\bigr)
\ge\eta F+\kappa+1
=\eta\frac{q^m-1}{q-1}+\kappa+1.
\)
This completes the proof.
\end{proof}

\begin{remark}
Taking \(\ell=0\) and \(\kappa=0\) in
Theorem~\ref{thm:primitive-Galois-parameters} gives \(b=0\),
\(\delta=\eta q^{m-1}+1\), and
\[
 2\le\eta\le q-2,\qquad
 1\le q-\eta\le\left\lfloor\frac q2\right\rfloor.
\]
This recovers the positive-dimensional cases of
\cite[Theorem~4]{dong2026}. The endpoint \(\eta=q-1\) gives the zero code.
\end{remark}

\begin{theorem}\label{thm:primitive-Hermitian-Galois-parameters}
Let \(m\ge2\), \(0\le\ell<s\), \(2\ell\le s\), and
\(n=q^m-1\). Let \(\eta\) and \(\kappa\) be integers satisfying
\[
 2\le q-\eta\le p^\ell,
 \qquad
 0\le\kappa\le
 \min\left\{
 q-\eta-1,\ 
 \left\lfloor\frac{(q-\eta)^m-3}{m}\right\rfloor
 \right\}.
\]
Put \(F=(q^m-1)/(q-1)\), \(b=-\kappa\), and
\(\delta=\eta F+\kappa+2\). Then \(\C(q,n,\delta,b)\) is
\(\ell\)-Galois self-orthogonal with parameters
\[
 \left[q^m-1,\ (q-\eta)^m-2-\kappa m,\ d\right]_q,
 \qquad
 d\ge
 \begin{cases}
  \eta F+\kappa+2,&0\le\kappa<q-\eta-1,\\
  \eta F+q+2,&\kappa=q-\eta-1.
 \end{cases}
\]
\end{theorem}

\begin{proof}
Put
\[
 c=\eta F,\qquad
 T_0=T(0,c),\qquad
 T=T(-\kappa,c).
\]
Also put \(\tau=p^{s-\ell}\). Then \(q=p^\ell\tau\), and
\(2\ell\le s\) implies \(p^\ell\le\tau\). By
Proposition~\ref{prop:dual-set}, self-orthogonality is equivalent to
\(T\cup T^{-\tau}=\Z_n\). Since \(T^q=T\) and \(\tau p^\ell=q\),
applying the multiplier \(-p^\ell\) shows that this is equivalent to
\(T\cup T^{-p^\ell}=\Z_n\). We first show that every
\(q\)-cyclotomic coset \(H\) satisfies \(H\subseteq T_0\) or
\(H^{-p^\ell}\subseteq T_0\). Fix \(H\in\mathcal Q\). If
\(H\subseteq T_0\), the first alternative holds and the proof for this
\(H\) is complete. Assume henceforth that \(H\not\subseteq T_0\) and
choose \(x\in H\) with
\(m\)-digit expansion \(x=\sum_{j=0}^{m-1}x_jq^j\). If some
\(x_j\le\eta-1\), rotating this digit to the leading position gives
a representative of \(H\) not exceeding
\[
 (\eta-1)q^{m-1}+(q^{m-1}-1)
 =\eta q^{m-1}-1
 <\eta F=c,
\]
a contradiction. Hence \(x_j\ge\eta\) for every \(j\).

Decompose each digit as
\[
 x_j=a_j+\tau v_j,\qquad
 0\le a_j<\tau,\qquad 0\le v_j<p^\ell.
\]
Since \(x_j\ge\eta\) and \(q=p^\ell\tau\), we have
\[
 a_j=x_j-\tau v_j
 \ge\eta-\tau(p^\ell-1)
 =\tau-(q-\eta).
\]
Using \(a_{j-1}\le\tau-1\), we also obtain
\[
 v_{j-1}
 \ge\frac{\eta-(\tau-1)}{\tau}
 =p^\ell-1+\frac{1-(q-\eta)}{\tau}.
\]
Because \(2\le q-\eta\le p^\ell\le\tau\), the last fraction lies in
\((-1,0]\). Thus \(v_{j-1}\ge p^\ell-1\), and since
\(v_{j-1}\le p^\ell-1\), we have \(v_j=p^\ell-1\) for every \(j\).

We next determine the \(q\)-adic digits of \(p^\ell x\bmod n\).
Using \(p^\ell x_j=p^\ell a_j+qv_j\) and
\(q^m\equiv1\pmod n\), we have
\[
\begin{aligned}
 p^\ell x
 &=\sum_{j=0}^{m-1}(p^\ell a_j+qv_j)q^j\\
 &\equiv\sum_{j=0}^{m-1}p^\ell a_jq^j
        +\sum_{j=0}^{m-1}v_jq^{j+1}\\
 &\equiv\sum_{j=0}^{m-1}(p^\ell a_j+v_{j-1})q^j
 \pmod n,
\end{aligned}
\]
where indices are taken modulo \(m\). Since
\(0\le p^\ell a_j+v_{j-1}\le q-1\), these coefficients are valid
\(q\)-adic digits without carries. Therefore the \(j\)-th digit of
\(p^\ell x\bmod n\) is
\[
 y_j=p^\ell a_j+v_{j-1}.
\]
Because \(x\not\equiv0\pmod n\) and \(\gcd(p^\ell,n)=1\), the least
nonnegative residue \(r=p^\ell x\bmod n\) is nonzero, and
\(-r\bmod n=n-r\). Since \(n=(q-1)\cdots(q-1)_q\), subtracting
the digits \(y_j\) of \(r\) digitwise gives \(-p^\ell x\bmod n\) the
\(q\)-adic digits \(z_j=q-1-y_j\). Moreover,
\[
 y_j
 \ge p^\ell\bigl(\tau-(q-\eta)\bigr)+(p^\ell-1)
 =q-p^\ell(q-\eta)+p^\ell-1.
\]
Consequently,
\[
 z_j\le p^\ell(q-\eta-1).
\]
We claim that \(p^\ell(q-\eta-1)\le\eta\). Indeed,
\[
 \eta-p^\ell(q-\eta-1)
 =q+p^\ell-(q-\eta)(p^\ell+1).
\]
Using \(q=p^\ell\tau\) and \(q-\eta\le p^\ell\), we get
\[
 q+p^\ell-(q-\eta)(p^\ell+1)
 \ge p^\ell\tau+p^\ell-p^\ell(p^\ell+1)
 =p^\ell(\tau-p^\ell)\ge0.
\]
Thus \(z_j\le\eta\) for every \(j\). Since
\(-p^\ell x\bmod n=\sum_{j=0}^{m-1}z_jq^j\), we therefore have
\[
 -p^\ell x\bmod n
 \le\sum_{j=0}^{m-1}\eta q^j
 =\eta\frac{q^m-1}{q-1}
 =\eta F=c.
\]
Thus \(-p^\ell x\bmod n\le c\), which gives
\(H^{-p^\ell}\subseteq T_0\), as required.

By \(b=-\kappa\) and
\(b+\delta-2=\eta F=c\), we have
\[
 T=T_0\cup\bigcup_{u=1}^{\kappa}C_{n-u},
\]
where the union is empty when \(\kappa=0\). Since
\(T\supseteq T_0\), every coset \(H\) satisfies \(H\subseteq T\) or
\(H^{-p^\ell}\subseteq T\), and hence \(T\cup T^{-p^\ell}=\Z_n\).
By \(T^q=T\) and the equivalence above,
\(T\cup T^{-\tau}=\Z_n\). Proposition~\ref{prop:dual-set} now
shows that \(\C(q,n,\delta,b)\) is \(\ell\)-Galois self-orthogonal.

A residue is outside \(T_0\) precisely when it is represented by
a tuple in \(\{\eta,\ldots,q-1\}^m\) other than the all-\(\eta\)
tuple (which represents \(\eta F=c\)) and the all-\((q-1)\) tuple
(which represents \(0\bmod n\)). Hence
\(|\Z_n\setminus T_0|=(q-\eta)^m-2\). For each
\(1\le u\le\kappa\le q-\eta-1\),
\[
 n-u=(q-1,\ldots,q-1,q-1-u)_q,
\]
and \(q-1-u\ge\eta\). Thus each \(C_{n-u}\) lies entirely outside
\(T_0\), has exactly \(m\) elements because it contains a unique
digit different from \(q-1\), and these cosets are pairwise disjoint.
Therefore
\[
 \dim\C(q,n,\delta,b)
 =n-|T|
 =(q-\eta)^m-2-\kappa m,
\]
which is positive by the stated upper bound on \(\kappa\).

By construction, \(J(-\kappa,\eta F)\subseteq T\), so the BCH
bound gives \(d\ge\eta F+\kappa+2\).

We now consider the case where \(\kappa=q-\eta-1\) is admissible.  For every integer
\(q-\eta\le u\le q-1\), the units digit of
\(n-u=(q-1,\ldots,q-1,q-1-u)_q\) is at most \(\eta-1\).
Rotating this digit to the leading position gives a representative
less than \(\eta q^{m-1}\), so \(n-u\in T_0\).
Together with the residues already in \(J(-\kappa,\eta F)\),
this gives \(n-u\in T\) for \(1\le u\le q-1\).
Since \(T^q=T\) and \(n-1\in T\), we also have \(n-q\in T\).
Thus
\[
 J(-q,\eta F)\subseteq T.
\]
Since the dimension is positive, \(T\ne\Z_n\). Thus this interval
has \(\eta F+q+1<n\) consecutive residues. The BCH bound yields
\(d\ge\eta F+q+2=\delta+\eta+1\).
\end{proof}

\begin{remark}
Taking \(\kappa=0\), \(s\) even, \(\ell=s/2\), and \(\eta=\lambda\) in
Theorem~\ref{thm:primitive-Hermitian-Galois-parameters} gives
\(p^\ell=\sqrt q\) and
\[
 2\le q-\lambda\le\sqrt q,
\]
together with
\(\delta=\lambda(q^m-1)/(q-1)+2\) and parameters
\(
\bigl[q^m-1,\,(q-\lambda)^m-2,\, 
\ge\lambda(q^m-1)/(q-1)+2\bigr]_q.
\)
This recovers the Hermitian family in \cite[Theorem~8]{dong2026}
for \(q-\sqrt q\le\lambda\le q-2\). The endpoint \(\lambda=q-1\)
would give \(\delta=n+2\), outside the prescribed range.
\end{remark}

\par
\begin{remark}
For each code in Table~\ref{tab:sharp-primitive}, the computed minimum
distance \(d\) equals the lower bound  in the indicated theorem.
The first five parameter sets also appear in \cite[Table~II]{dong2026}. Other parameter sets is not covered in \cite{dong2026}.
Each value of \(\ell\) is an admissible order for the indicated construction.
Here ``Best known by \cite{grassl}'' means that the minimum distance attains the current lower bound recorded in
Grassl's code tables~\cite{grassl}, without asserting optimality. The label ``Optimal by \cite{grassl}''
means that the distance meets both the lower and upper bounds recorded there.
The label ``Optimal by Griesmer bound'' means that the distance attains the Griesmer bound.
\begin{table}[H]
\centering
\small
\caption{Primitive Galois self-orthogonal BCH codes attaining the stated distance bounds.}
\label{tab:sharp-primitive}
\setlength{\tabcolsep}{4pt}
\begin{tabular}{@{}crrrrrrrll@{}}
\toprule
Theorem & $q$ & $m$ & $\eta$ & $\delta$ & $b$ & $\ell$ & $L$ & Parameters $[n,k,d]_q$ & Optimality \\
\midrule
\ref{thm:primitive-Galois-parameters} & 4 & 3 & 2 & 33 & 0 & 0 & 43 & $[63,7,43]_4$ & Optimal by \cite{grassl} \\
 & 4 & 4 & 2 & 129 & 0 & 0 & 171 & $[255,15,171]_4$ & Best known by \cite{grassl} \\
 & 5 & 2 & 3 & 16 & 0 & 0 & 19 & $[24,3,19]_5$ & Optimal by Griesmer bound \\
 & 7 & 2 & 4 & 29 & 0 & 0 & 33 & $[48,8,33]_7$ & Best known by \cite{grassl} \\
 & 8 & 2 & 4 & 33 & 0 & 0 & 37 & $[63,15,37]_8$ & Best known by \cite{grassl} \\
 & 8 & 2 & 4 & 34 & $-1$ & 0 & 38 & $[63,13,38]_8$ & Best known by \cite{grassl} \\
 & 27 & 2 & 25 & 676 & 0 & 2 & 701 & $[728,3,701]_{27}$ & Optimal by Griesmer bound \\
\midrule
\ref{thm:primitive-Hermitian-Galois-parameters} & 4 & 4 & 2 & 173 & $-1$ & 1 & 176 & $[255,10,176]_4$ & Best known by \cite{grassl} \\
 & 8 & 3 & 6 & 441 & $-1$ & 1 & 448 & $[511,3,448]_8$ & Optimal by Griesmer bound \\
 & 32 & 2 & 29 & 961 & $-2$ & 2 & 991 & $[1023,3,991]_{32}$ & Optimal by Griesmer bound \\
 & 125 & 2 & 122 & 15376 & $-2$ & 1 & 15499 & $[15624,3,15499]_{125}$ & Optimal by Griesmer bound \\
\bottomrule
\end{tabular}
\end{table}
\end{remark}

\section{Solution to Research Problem 1: Dimensions of primitive BCH codes}\label{sec:primitive}

This section resolves Research Problem~1 of \cite{dong2026} by deriving an exact dimension formula valid when \(p=2\) and the extension degree is odd in the stated range. Let
\[
  n=q^m-1,\qquad p=2,\qquad m\ge3\text{ odd}.
\]
Put
\[
 k_m=\dim \C(q,q^m-1,\Delta_1+2,0).
\]
By \cite[Theorem 2]{dong2026}, the primitive BCH code \(\C(q,n,\delta,0)\)
is Euclidean self-orthogonal if and only if \(\delta\ge\Delta_1+2\),
where \(\Delta_1\) is given in \eqref{eq:Delta1-original}.
Write
\[
  h=\frac q2+1.
\]

For \(m\ge1\), let \((x_{m-1},\ldots,x_0)_q\) be a \(q\)-adic word
with digits \(x_i\in\{0,1,\ldots,q-1\}\).  Its integer value is
\[
  (x_{m-1},\ldots,x_0)_q=\sum_{i=0}^{m-1}x_iq^i.
\]
For \(0\le x<q^m\), we also write \((x)_q\) for its length-\(m\)
expansion, padded with leading zeros when necessary.
Words of the same length are compared lexicographically, and \(R\)
denotes left cyclic rotation (with \(R^j\) its \(j\)-fold iterate):
\[
  R(x_{m-1},x_{m-2},\ldots,x_0)_q
  =(x_{m-2},\ldots,x_0,x_{m-1})_q.
\]
For representatives in \([0,q^m-2]\), this is exactly multiplication by
\(q\) modulo \(q^m-1\). The same rotation notation is used for words
over any ordered digit alphabet.

\begin{proposition}[\(q\)-adic form of \(\Delta_1\)]
For \(p=2\) and odd \(m\ge3\),
\begin{equation*}
  (\Delta_1)_q
  =(h-2,h-2,h-1,h-2,h-1,\ldots,h-2,h-1)_q,
\end{equation*}
with \(m\) digits, beginning with two digits \(h-2\) and ending with \(h-1\).
\end{proposition}

\begin{proof}
Write \(m=2r+1\). Since \(0\le h-2<h-1<q\), the proposed word has valid digits. Its value is
\begin{align*}
 (h-2)\frac{q^m-1}{q-1}+\sum_{j=0}^{r-1}q^{2j}
 &=\left(\frac q2-1\right)\frac{q^m-1}{q-1}
   +\frac{q^{m-1}-1}{q^2-1}\\
 &=\frac{(q^2-2)(q^m-1)-2}{2q(q+1)}=\Delta_1.
\end{align*}

\end{proof}

Let \(\mathcal A=\{0,1,\ldots,h-1\}\) be the normalized digit alphabet,
and write \(\mathcal A^m\) for the set of words of length \(m\) over it.
Define the normalized digit word of \(\Delta_1\)
\begin{equation*}
P_m=(0,0,1,0,1,\ldots,0,1)\in \mathcal A^m.
\end{equation*}
For \(m=2r+1\) with \(r\ge1\), explicitly \(P_m=00(10)^{r-1}1\).  Here
juxtaposition denotes concatenation, and \((10)^j\) denotes the
\(j\)-fold repetition of the two-symbol word \(10\).

\begin{theorem}
\label{thm:dimension-rotation}
For \(p=2\), odd \(m\ge3\), and \(n=q^m-1\),
\begin{equation*}
  \dim \C(q,n,\Delta_1+2,0)
  =
  \left|\left\{w\in\mathcal A^m:
  \min_{0\le j<m}R^j(w)>P_m\right\}\right|-1.
\end{equation*}
The subtraction excludes the word \((h-1,\ldots,h-1)\), whose
unnormalized value is \(q^m-1\).
\end{theorem}

\begin{proof}
For \(x\in\Z_n\), multiplication by \(q\) rotates \((x)_q\). Therefore
\begin{equation}\label{eq:all-rotations-above}
 x\notin T(0,\Delta_1)\iff \min_{0\le j<m}R^j((x)_q)>(\Delta_1)_q,
\end{equation}
where words are compared lexicographically, and minima over rotations below always range over \(0\le j<m\). If a digit is less than \(h-2\), rotating it to the first position yields a value
\[
 \le (h-2)q^{m-1}-1<(h-2)q^{m-1}\le\Delta_1,
\]
which contradicts \eqref{eq:all-rotations-above}. Thus all digits lie in \(\{h-2,\ldots,q-1\}\). Subtracting \(h-2\) from every digit sends \((x)_q\) to \(w\in\mathcal A^m\)
and \((\Delta_1)_q\) to \(P_m\). This map commutes with rotations and preserves lexicographic order. Consequently
\[
 \dim \C=n-|T(0,\Delta_1)|
 =\bigl|\{w\in\mathcal A^m:\min_jR^j(w)>P_m\}\bigr|-1.
\]
The correction removes the unique word \((h-1,\ldots,h-1)\) corresponding to \(x=q^m-1\).
\end{proof}

The minimum-rotation condition in Theorem~\ref{thm:dimension-rotation}
is equivalent to avoidance of a finite family of circular factors.

\begin{proposition}\label{prop:forbidden-family}
Let \(m=2r+1\) with \(r\ge1\). A circular factor is a consecutive block
of symbols, allowing wraparound at the end of the word.
A word \(w\in\mathcal A^m\) satisfies
\(\min_jR^j(w)\le P_m\) if and only if, as a circular word, it contains one
of the factors
\begin{equation*}
  00(10)^j0\quad(0\le j\le r-1),
  \qquad
  00(10)^{r-1}1.
\end{equation*}
\end{proposition}

\begin{proof}
For a rotation \(z=R^u(w)\), \(0\le u<m\), lexicographic comparison with \(P_m=00(10)^{r-1}1\) gives
\begin{align*}
 z=P_m&\iff z=00(10)^{r-1}1,\\
 z<P_m&\iff z=00(10)^j0v\quad\text{for some }0\le j<r,
\end{align*}
where \(v\) is any suffix of the required length. The first smaller symbol must be \(0\) at a position occupied by
\(1\) in \(P_m\). Taking all rotations gives the equivalence.
\end{proof}

Direct enumeration for \(m=3,5\) provides initial values for the
recurrence derived below.

\begin{theorem}
For \(p=2\) and \(m=3\),
\[
  \dim \C(q,q^3-1,\Delta_1+2,0)=h^3-5.
\]
\end{theorem}

\begin{proof}
By Proposition~\ref{prop:forbidden-family}, the bad words are
\[
 \{000\}\ \dot\cup\ \{001,010,100\}.
\]
Thus \(\dim \C=h^3-(1+3)-1=h^3-5\).
\end{proof}

\begin{theorem}
For \(p=2\) and \(m=5\),
\[
  \dim \C(q,q^5-1,\Delta_1+2,0)
  =h^5-5h^2+5h-7.
\]
\end{theorem}

\begin{proof}
By Proposition~\ref{prop:forbidden-family}, the bad words contain
\(000\), \(00100\), or \(00101\) cyclically. With exactly three zeros,
there are \(5(h-1)^2\) words containing \(000\) and five rotations of
\(00101\). With four zeros there are \(5(h-1)\) words, and with five
zeros there is one. Hence
\[
 k_5=h^5-\bigl(5(h-1)^2+5+5(h-1)+1\bigr)-1
 =h^5-5h^2+5h-7.
\]
\end{proof}

For a square matrix \(M\), let \(\tr(M)\) denote its trace.
Let \(m=2r+1\) and let \(A_m\) be the \(m\times m\) matrix defined by
\begin{equation}\label{eq:transfer-matrix}
 (A_m)_{j,0}=\begin{cases}
 h-1,&j=0\text{ or }j\text{ odd},\\
 h-2,&j\ge2\text{ even},
 \end{cases}
 \qquad (A_m)_{j,j+1}=1\quad(0\le j<m-1),
\end{equation}
with all other entries zero. The dependence on \(h\) is implicit.

\begin{theorem}\label{thm:all-period}
For \(p=2\), odd \(m=2r+1\) with \(r\ge1\), and
\(h=q/2+1\),
\begin{equation}\label{eq:all-period-dim}
  \dim \C(q,q^m-1,\Delta_1+2,0)
  =\tr\!\left(A_m^m\right)-1.
\end{equation}
\end{theorem}

\begin{proof}
Let $P_m=v_0\cdots v_{m-1}$ and let $u_j=v_0\cdots v_{j-1}$, with
$u_0$ empty. Put
\[
 \mathcal W=\{w\in\mathcal A^m:\min_{0\le i<m}R^i(w)>P_m\},\qquad
 \mathcal B_{j+1}=\{u_ja:a\in\mathcal A,\ a>v_j\}
 \quad(0\le j<m).
\]
Since $v_j=0$ for $j=0$ or $j$ odd, and $v_j=1$ otherwise,
\[
 |\mathcal B_{j+1}|=h-1-v_j=(A_m)_{j,0}.
\]
Every block ends in a nonzero symbol. It contains $00$ if and only if
$j\ge2$, in which case $00$ occurs only at its beginning.

We show that $w\in\mathcal W$ if and only if it admits a circular
partition into blocks from $\bigcup_{j=1}^m\mathcal B_j$, and that this
partition is unique.

Suppose first that $w\in\mathcal W$. If $w$ has no circular occurrence
of $00$, each zero is followed by a nonzero symbol. Pairing each zero
with its successor gives disjoint blocks in $\mathcal B_2$. The remaining
symbols form blocks in $\mathcal B_1$. This partition is unique.

If $w$ contains $00$ cyclically, cut the circle at an occurrence of $00$
and write $w=w_0\cdots w_{m-1}$ with $w_0=w_1=0$.
For every $0\le i<m$, the first position $j$ at which $R^i(w)$ differs
from $P_m$ satisfies
\[
 w_{i+t}=v_t\quad(0\le t<j),\qquad w_{i+j}>v_j,
\]
where subscripts on $w$ are read modulo $m$. Thus the unique block
beginning at $i$ is
\[
 w_i\cdots w_{i+j}=u_jw_{i+j}\in\mathcal B_{j+1}.
\]
Indeed, any block beginning at $i$ must end at this first differing
position. No such block can cross the chosen cut: if $i+j=m$, its last
symbol is $w_0=0$. If $i+j>m$, it contains $w_0w_1=00$ at a position
other than its beginning. Both contradict the block properties above.
Consequently, taking successive blocks from position $0$ yields
\[
 w=b_1\cdots b_t,\qquad b_a\in\bigcup_{j=1}^m\mathcal B_j,
 \qquad \sum_{a=1}^t|b_a|=m,
\]
where $|b_a|$ denotes the length of the block. In any circular partition,
each occurrence of $00$ must begin a block, since all blocks end in a
nonzero symbol and contain $00$ only at their beginning. Starting at
$w_0w_1=00$, the first-difference property therefore forces every block,
proving uniqueness.

Conversely, suppose $w$ is a circular concatenation of these blocks.
Every occurrence of $00$ begins a block $u_ja$ with $a>v_j$.
Hence, for each $0\le i<m$,
\[
 \begin{cases}
 (w_i,w_{i+1})\ne(0,0) &\Longrightarrow R^i(w)>P_m,\\
 (w_i,w_{i+1})=(0,0) &\Longrightarrow R^i(w)=u_ja\cdots>P_m.
 \end{cases}
\]
Thus $w\in\mathcal W$, as required.

For a formal power series $F(z)$, write $[z^i]F(z)$ for its coefficient
of $z^i$. Define
\[
 B(z)=\sum_{j=1}^{m}|\mathcal B_j|z^j
 =\sum_{j=0}^{m-1}(A_m)_{j,0}z^{j+1}.
\]
Let $\mathcal W_t$ consist of the words in $\mathcal W$ having $t$ blocks.
Count the pairs consisting of a word in $\mathcal W_t$ and a marked
block in its unique circular partition. Each word gives $t$ choices.
Equivalently, there are $m$ choices for the initial position of the
marked block, followed by an ordered list of $t$ blocks of total length
$m$. Thus
\begin{align*}
 t|\mathcal W_t|
 &=m\sum_{\substack{\ell_1+\cdots+\ell_t=m\\\ell_1,\ldots,\ell_t\ge1}}
       \prod_{a=1}^{t}|\mathcal B_{\ell_a}|\\
 &=m[z^m]B(z)^t.
\end{align*}
As $B(0)=0$, we obtain
\begin{equation}\label{eq:block-count}
 |\mathcal W|=\sum_{t=1}^m|\mathcal W_t|
 =m[z^m]\sum_{t\ge1}\frac{B(z)^t}{t}
 =-m[z^m]\log(1-B(z)),
\end{equation}
where $\log$ is the formal natural logarithm.

Let $I$ denote the identity matrix and let $\mu_1,\ldots,\mu_m$ be the
eigenvalues of $A_m$, counted with algebraic multiplicity. Expanding the
determinant along its first column yields
\[
 \det(I-zA_m)=1-\sum_{j=0}^{m-1}(A_m)_{j,0}z^{j+1}
 =1-B(z)=\prod_{i=1}^m(1-\mu_i z).
\]
Consequently,
\begin{align*}
 -\log\det(I-zA_m)
 &=-\sum_{i=1}^m\log(1-\mu_i z)\\
 &=\sum_{t\ge1}\frac{\sum_{i=1}^m\mu_i^t}{t}z^t
 =\sum_{t\ge1}\frac{\tr(A_m^t)}{t}z^t.
\end{align*}
By Theorem~\ref{thm:dimension-rotation} and \eqref{eq:block-count},
\begin{align*}
 k_m&=|\mathcal W|-1\\
 &=-m[z^m]\log\det(I-zA_m)-1\\
 &=\tr(A_m^m)-1.
\end{align*}
\end{proof}

Put $G(z)=1-(h-1)z-hz^2+z^3$. By \eqref{eq:transfer-matrix} and
the determinant identity in the preceding proof,
\begin{align*}
 (1-z^2)\det(I-zA_m)
 &=G(z)+(h-1)z^{m+1}+(h-2)z^{m+2}\\
 &\equiv G(z)\pmod{z^{m+1}}.
\end{align*}
Since $G(0)=1$, the formal series
\[
 \frac{(1-z^2)\det(I-zA_m)}{G(z)}
 =1+z^{m+1}\frac{h-1+(h-2)z}{G(z)}
\]
has formal logarithm divisible by $z^{m+1}$. Hence
\[
 \log(1-z^2)+\log\det(I-zA_m)
 \equiv\log G(z)\pmod{z^{m+1}}.
\]
Since $m$ is odd,
\[
 [z^m]\log(1-z^2)
 =-[z^m]\sum_{j\ge1}\frac{z^{2j}}{j}=0.
\]
Extracting the coefficient of $z^m$ and applying the trace identity in
the preceding proof gives
\begin{equation}\label{eq:trace-log-cubic}
 \tr(A_m^m)=-m[z^m]\log G(z).
\end{equation}
\begin{theorem}\label{thm:spectral-dimension}
Let \(p=2\), \(h=q/2+1\), and \(m\ge3\) be odd.
The polynomial
\[
 f(X)=X^3-(h-1)X^2-hX+1
\]
has three distinct real roots \(\lambda_1,\lambda_2,\lambda_3\) satisfying
\[
 -h<\lambda_1<-1,\qquad 0<\lambda_2<1,\qquad 1<\lambda_3<h.
\]
Moreover,
\begin{equation}\label{eq:spectral-dimension}
  \dim \C(q,q^m-1,\Delta_1+2,0)
  =\lambda_1^m+\lambda_2^m+\lambda_3^m-1.
\end{equation}
\end{theorem}

\begin{proof}
Since $h\ge2$, we have
\begin{align*}
 f(-h)&=1-2h^2(h-1)<0, & f(-1)&=1>0,\\
 f(0)&=1>0, & f(1)&=3-2h<0,\\
 f(h)&=1>0.
\end{align*}
By the intermediate value theorem, $f$ has a root in each of the
disjoint intervals $(-h,-1)$, $(0,1)$ and $(1,h)$.
As $f$ has degree three, these are its three distinct real roots, and
\[
 f(X)=\prod_{i=1}^3(X-\lambda_i).
\]
Taking the reciprocal polynomial gives
\[
 G(z)=z^3 f(1/z)=\prod_{i=1}^3(1-\lambda_i z).
\]
The formal logarithm therefore yields
\[
 -\log G(z)=\sum_{j\ge1}\frac{\lambda_1^j+\lambda_2^j+\lambda_3^j}{j}z^j.
\]
Equations \eqref{eq:all-period-dim} and \eqref{eq:trace-log-cubic}
now give \eqref{eq:spectral-dimension}.
\end{proof}

Keep the notation \(k_m\) for odd extension degrees, and set
\(k_1=h-2\) as a formal initial value.
By Theorem~\ref{thm:spectral-dimension} and Vieta's formulas,
\(k_m+1=\sum_{i=1}^3\lambda_i^m\) for all odd \(m\ge1\).

\begin{corollary}\label{cor:fixed-recurrence}
For odd \(m\ge7\),
\begin{equation}\label{eq:d-recurrence}
 k_m=(h^2+1)k_{m-2}-(h^2+2h-2)k_{m-4}
       +k_{m-6}+3-2h,
\end{equation}
with initial values
\[
 k_1=h-2,\qquad k_3=h^3-5,\qquad k_5=h^5-5h^2+5h-7.
\]
\end{corollary}

\begin{proof}
By Vieta's formulas applied to $f(X)$,
\[
 \sum_{i=1}^3\lambda_i=h-1,\qquad
 \sum_{1\le i<j\le3}\lambda_i\lambda_j=-h,\qquad
 \prod_{i=1}^3\lambda_i=-1.
\]
It follows that
\begin{align*}
 \sum_{i=1}^3\lambda_i^2
 &=\left(\sum_{i=1}^3\lambda_i\right)^2
   -2\sum_{1\le i<j\le3}\lambda_i\lambda_j
 =h^2+1,\\
 \sum_{1\le i<j\le3}\lambda_i^2\lambda_j^2
 &=\left(\sum_{1\le i<j\le3}\lambda_i\lambda_j\right)^2
   -2\left(\prod_{i=1}^3\lambda_i\right)
       \left(\sum_{i=1}^3\lambda_i\right)
 =h^2+2h-2,\\
 \prod_{i=1}^3\lambda_i^2&=1.
\end{align*}
Consequently,
\[
 \prod_{i=1}^3(X-\lambda_i^2)
 =X^3-(h^2+1)X^2+(h^2+2h-2)X-1.
\]
Substituting $X=\lambda_i^2$ and multiplying by $\lambda_i^{m-6}$
gives
\[
 \lambda_i^m=(h^2+1)\lambda_i^{m-2}
 -(h^2+2h-2)\lambda_i^{m-4}+\lambda_i^{m-6}.
\]
Summing over $i=1,2,3$, we obtain
\begin{align*}
 k_m+1
 &=(h^2+1)(k_{m-2}+1)\\
 &\quad-(h^2+2h-2)(k_{m-4}+1)+(k_{m-6}+1).
\end{align*}
This yields \eqref{eq:d-recurrence}.
The initial values $k_3$ and $k_5$ were obtained by direct enumeration
above, and $k_1=h-2=\sum_{i=1}^3\lambda_i-1$.
\end{proof}

For example, the recurrence gives
\begin{align*}
 k_7&=h^7-7h^4+7h^3-7h^2+14h-16,\\
 k_9&=h^9-9h^6+9h^5-9h^4+27h^3-36h^2+36h-32.
\end{align*}
\section{Solution to Research Problem 2: Hermitian self-orthogonality}\label{sec:projective}

This section addresses Research Problem~2 of \cite{dong2026}. We first derive an exact criterion for arbitrary admissible lengths and integers \(b\), then give an explicit condition on the designed distance for lengths divisible by \(q+1\) and obtain bounds for the remaining lengths.

In this section, \(Q=q^2\) is the code alphabet size, where \(q\) is a prime power.
Let \(n\ge2\) with \(\gcd(n,q)=1\). The cosets, coset leaders and defining
sets below are taken with respect to \(Q\).
For \(x=(x_0,\ldots,x_{n-1})\) and
\(y=(y_0,\ldots,y_{n-1})\) in \(\F_Q^n\), the Hermitian inner
product used below is
\(\langle x,y\rangle_H=\sum_{i=0}^{n-1}x_i y_i^q\).

\begin{lemma}
For a \(Q\)-cyclotomic coset \(H\) modulo \(n\), the map
\(H\mapsto H^{-q}\) defines an involution on the set of such cosets. Each orbit consists of one or two \(Q\)-cosets.
\end{lemma}
\begin{proof}
Since \(\gcd(n,q)=1\), multiplication by \(-q\) permutes the
\(Q\)-cyclotomic cosets, and
\[
 (H^{-q})^{-q}=H^{q^2}=H.
\]
Thus each orbit has size one or two.
\end{proof}

Let \(\mathcal P\) be the collection of sets \(P=H\cup H^{-q}\),
where \(H\) ranges over the \(Q\)-cyclotomic cosets modulo \(n\).
Let \(\Delta_4\) be the largest coset leader
\(a\) modulo \(n\) satisfying
\[
  a\le\cl(n-qa).
\]
For projective lengths, this is precisely the quantity in
\cite[Theorem 9]{dong2026}. The following lemma gives an equivalent
expression valid for any length coprime to \(q\).

\begin{lemma}
The quantity \(\Delta_4\) defined above satisfies
\begin{equation*}
  \Delta_4=\max_{P\in\mathcal P}\min P.
\end{equation*}
\end{lemma}

\begin{proof}
Since \(C_a^{-q}=C_{-qa}\) and \((C_a^{-q})^{-q}=C_a\),
for any \(P\in\mathcal P\) and \(a\in P\), we have
\[
  P=C_a\cup C_{-qa}.
\]
We show that
\[
  \{\min P:P\in\mathcal P\}
  =\{a\in\Z_n:a=\cl(a),\ a\le\cl(n-qa)\}.
\]
For any \(P\in\mathcal P\), let \(a=\min P\). As
\(a\in C_a\subseteq P\), we have
\[
  a=\min P\le\min C_a\le a,
\]
so \(a=\cl(a)\). Moreover, since \(C_{-qa}\subseteq P\),
\[
  a=\min P\le\min C_{-qa}=\cl(n-qa).
\]
Conversely, let \(a\in\Z_n\) satisfy \(a=\cl(a)\) and
\(a\le\cl(n-qa)\). Taking \(P=C_a\cup C_{-qa}\in\mathcal P\), we obtain
\[
  \min P=\min\{\cl(a),\cl(n-qa)\}=a.
\]
This proves the set equality. Taking the maximum on both sides yields
\[
  \max_{P\in\mathcal P}\min P
  =\max\{a\in\Z_n:a=\cl(a),\ a\le\cl(n-qa)\}
  =\Delta_4.
\]
\end{proof}

The following theorem characterizes Hermitian self-orthogonality for
arbitrary lengths coprime to \(q\). Since \(b\) is taken modulo \(n\),
it suffices to consider \(-n+1\le b\le0\).

\begin{theorem}
\label{thm:projective-extrema}
Let \(Q=q^2\), \(\gcd(n,q)=1\), \(-n+1\le b\le0\), and
\(2\le\delta\le n\). The BCH code \(\C(Q,n,\delta,b)\) is Hermitian
self-orthogonal if and only if
\begin{equation}\label{eq:hermitian-criterion}
 b+\delta-2\ge c_{\min}(b),
\end{equation}
where
\begin{equation}\label{eq:cmin-extrema}
 c_{\min}(b)=\max\{\min P:P\in\mathcal P,\ \max P<n+b\}.
\end{equation}
\end{theorem}

\begin{proof}
Let \(c=b+\delta-2\). By Proposition~\ref{prop:dual-set}, the code is
Hermitian self-orthogonal if and only if
\begin{equation*}
 T(b,c)\cup T(b,c)^{-q}=\Z_n.
\end{equation*}
Since \(T(b,c)\) is a union of \(Q\)-cyclotomic cosets and the multiplier
\(-q\) is an involution on these cosets, we have
\begin{align*}
 &T(b,c)\cup T(b,c)^{-q}=\Z_n\\
 \iff{}& H\subseteq T(b,c)\ \text{or}\ H^{-q}\subseteq T(b,c)
       \quad\text{for every }H\in\mathcal Q\\
 \iff{}& J(b,c)\cap(H\cup H^{-q})\ne\varnothing
       \quad\text{for every }H\in\mathcal Q\\
 \iff{}& J(b,c)\cap P\ne\varnothing
       \quad\text{for every }P\in\mathcal P.
\end{align*}
Here \(\mathcal Q\) denotes the set of \(Q\)-cyclotomic cosets. The second
equivalence follows because a coset is contained in \(T(b,c)\) if and only
if it meets \(J(b,c)\).

Since \(\{0\}\in\mathcal P\) and \(b\le0\), the coverage condition requires
\(c\ge0\). For \(b<0\) and \(c\ge0\), we have
\[
 J(b,c)=\{n+b,\ldots,n-1\}\cup\{0,\ldots,c\}.
\]
For \(b=0\), the first set is empty and \(J(0,c)=\{0,\ldots,c\}\).
Thus, in either case, for every \(P\in\mathcal P\),
\begin{align*}
 J(b,c)\cap P\ne\varnothing
 &\iff \max P\ge n+b\ \text{or}\ \min P\le c\\
 &\iff \max P<n+b\ \Longrightarrow\ \min P\le c.
\end{align*}
The maximum in \eqref{eq:cmin-extrema} exists and is nonnegative,
since \(\{0\}\in\mathcal P\) and \(n+b\ge1\). Consequently, the coverage
condition is equivalent to
\[
 c\ge\max\{\min P:P\in\mathcal P,\ \max P<n+b\}=c_{\min}(b).
\]
This also excludes \(c<0\). Substituting \(c=b+\delta-2\) gives
\eqref{eq:hermitian-criterion}.
\end{proof}

\begin{corollary}
Under the hypotheses of Theorem~\ref{thm:projective-extrema},
\begin{equation*}
 c_{\min}(b)=
 \begin{cases}
  0,&-n+1\le b\le-\Delta_4,\ b<0,\\
  \Delta_4,&b=0.
 \end{cases}
\end{equation*}
In particular, for projective lengths \(n=(Q^m-1)/(Q-1)\) with \(m\ge2\),
this recovers \cite[Theorems~9 and~10]{dong2026} on their respective
ranges. Theorem~\ref{thm:projective-extrema} also gives the criterion
for \(-\Delta_4<b<0\), the range of Research Problem~2 therein.
\end{corollary}

\begin{proof}
For each \(P\in\mathcal P\) other than \(\{0\}\), we have
\(P^{-1}\in\mathcal P\) and \(0\notin P\). Hence
\[
 \max P=n-\min P^{-1}\ge n-\Delta_4.
\]
If \(b\le-\Delta_4\), then \(\max P\ge n+b\) for all such \(P\),
so only \(\{0\}\) contributes to \eqref{eq:cmin-extrema} and
\(c_{\min}(b)=0\). If \(b=0\), all \(P\in\mathcal P\) satisfy
\(\max P<n\), and
\[
 c_{\min}(0)=\max_{P\in\mathcal P}\min P=\Delta_4.
\]
The corresponding conditions are \(b+\delta-2\ge0\) and
\(\delta\ge\Delta_4+2\), respectively.
\end{proof}
If \(2-b+c_{\min}(b)>n\), no admissible
designed distance yields a Hermitian self-orthogonal code.

For projective lengths satisfying \(q+1\mid m\), Dong, Li, and Qian
\cite[Corollary~3 and Theorem~11]{dong2026} characterized self-orthogonality at \(b=0\) and determined the dimension
of the code with designed distance \(\Delta_4+2\). We now characterize
self-orthogonality for all intermediate values of \(b\).

For the next lemma and theorem, assume that \(n=(Q^m-1)/(Q-1)\),
\(m\ge2\), and \(q+1\mid m\). Put
\begin{equation*}
  N=\frac{n}{q+1}=\frac{Q^m-1}{(Q-1)(q+1)}.
\end{equation*}
This is an integer because \(Q\equiv1\pmod{q+1}\) and
\(n\equiv m\pmod{q+1}\).
In particular, every multiple \(jN\) is a singleton
\(Q\)-cyclotomic orbit, because
\((Q-1)jN=(q-1)jn\).  The following lemma separates orbits between consecutive fixed points.

\begin{lemma}[Anchor separation]\label{lem:anchor-separation}
Let \(0\le j\le q\).  Every \((-q)\)-orbit \(P\) satisfies
\begin{equation}\label{eq:anchor-separation}
  \min P>jN \quad\Longrightarrow\quad \max P\ge(j+1)N.
\end{equation}
\end{lemma}

\begin{proof}
Since \(qN=n-N\), \(-qjN\equiv jN\pmod n\). For \(i=jN+u\), \(0<u<N\),
\[
 (-qi)\bmod n=
 \begin{cases}
 jN-qu,&qu\le jN,\\
 n+jN-qu,&qu>jN.
 \end{cases}
\]
The first value is strictly below \(jN\). The second exceeds \(n+jN-qN=(j+1)N\). Thus
\begin{equation*}
 i\in(jN,(j+1)N)\ \Longrightarrow\ (-qi)\bmod n\notin(jN,(j+1)N).
\end{equation*}
As \(P^{-q}=P\), no orbit lies entirely in this open interval. Equivalently,
\[
 \min P>jN\ \Longrightarrow\ \max P\ge(j+1)N.
\]
\end{proof}

Taking \(j=q\) in \eqref{eq:anchor-separation} gives
\(\min P\le qN\) for every orbit, since \(\max P<n=(q+1)N\).
The singleton orbit \(\{qN\}\) attains this bound.  Hence
\begin{equation*}
  \Delta_4=qN.
\end{equation*}

\begin{theorem}
\label{thm:divisible-staircase}
Assume \(q+1\mid m\).  For every integer
\(b\in(-\Delta_4,0)\), there is a unique \(k\in\{1,\ldots,q\}\) such
that
\begin{equation}\label{eq:staircase-index}
  -(q+1-k)N+1\le b\le-(q-k)N.
\end{equation}
For this \(k\),
\begin{equation*}
  c_{\min}(b)=kN,
\end{equation*}
and therefore
\begin{equation}\label{eq:closed-delta}
  \C(Q,n,\delta,b)\subseteq \C(Q,n,\delta,b)^{\perp_H}
  \quad\Longleftrightarrow\quad
  b+\delta-2\ge kN.
\end{equation}
\end{theorem}

\begin{proof}
The inequalities in \eqref{eq:staircase-index} are equivalent to
\[
 kN<n+b\le(k+1)N,
 \qquad k=\left\lfloor\frac{n+b-1}{N}\right\rfloor.
\]
Since \(-qN<b<0\), this determines a unique \(1\le k\le q\). The singleton orbit \(P=\{kN\}\) has \(\min P=\max P=kN<n+b\), giving \(c_{\min}(b)\ge kN\). Conversely, Lemma~\ref{lem:anchor-separation} gives
\begin{equation*}
 \min P>kN\ \Longrightarrow\ \max P\ge(k+1)N\ge n+b.
\end{equation*}
Therefore
\[
 c_{\min}(b)=\max_{\max P<n+b}\min P=kN.
\]
Equation \eqref{eq:closed-delta} follows from \eqref{eq:hermitian-criterion}.
\end{proof}

\begin{corollary}[Self-orthogonality for lengths divisible by \(q+1\)]
\label{cor:general-length-floor}
Let \(q\) be a prime power, \(Q=q^2\), and \(n=(q+1)N\) for an integer
\(N\ge1\) with \(\gcd(n,q)=1\). For every integer
\(-n+2\le b\le0\) and \(2\le\delta\le n\), the exact Hermitian self-orthogonality criterion is
\begin{equation}\label{eq:general-floor-criterion}
  \C(Q,n,\delta,b)\subseteq \C(Q,n,\delta,b)^{\perp_H}
  \quad\Longleftrightarrow\quad
  b+\delta-2\ge N\left\lfloor\frac{n+b-1}{N}\right\rfloor.
\end{equation}
In particular, for projective lengths with \(q+1\mid m\), the entire
range \(-n+2\le b\le0\) is covered by a single formula.
If the least integer \(\delta\) satisfying this inequality exceeds \(n\),
no designed distance in the prescribed range yields a self-orthogonal code.
\end{corollary}

\begin{proof}
The proof of Lemma~\ref{lem:anchor-separation} uses only \(n=(q+1)N\) and \(\gcd(n,q)=1\). For \(k=\lfloor(n+b-1)/N\rfloor\),
\[
 0\le k\le q,\qquad kN<n+b\le(k+1)N.
\]
Since \(\{kN\}\) is fixed and
\[
 \max P<n+b\ \Longrightarrow\ \min P\le kN,
\]
the orbit maximum in \eqref{eq:cmin-extrema} equals \(kN\). This argument applies also to \(b=0\), when the terminal interval is empty and the maximum ranges over all orbits. The general interval-coverage argument gives \eqref{eq:general-floor-criterion}.
\end{proof}

For example, when \(q=4\) and \(m=5\), one has
\(n=69\,905\), \(N=13\,981\), and \(\Delta_4=55\,924\).
Theorem~\ref{thm:divisible-staircase} gives
\begin{equation*}
  c_{\min}(b)=
  \begin{cases}
    13\,981,&-55\,923\le b\le-41\,943,\\[0.2em]
    27\,962,&-41\,942\le b\le-27\,962,\\[0.2em]
    41\,943,&-27\,961\le b\le-13\,981,\\[0.2em]
    55\,924,&-13\,980\le b\le-1.
  \end{cases}
\end{equation*}

Return to arbitrary lengths coprime to \(q\). By
Theorem~\ref{thm:projective-extrema},
\[
 \delta_{\min}(b)=2-b+c_{\min}(b)
\]
for \(-n+1\le b\le0\), with \(n+1\) denoting infeasibility.
Put \(N=n/(q+1)\), not necessarily an integer, and
\(g=\gcd(n,q+1)\). The integer fixed points of multiplication by
\(-q\) modulo \(n\) are precisely the multiples of \(n/g\) in \(\Z_n\).

\begin{theorem}\label{thm:deep-anchors}
For each integer \(-n+1\le b\le0\), choose the unique
\(j\in\{0,\ldots,q\}\) with \(jN<n+b\le(j+1)N\). Then
\[
 \frac ng\left\lfloor\frac{n+b-1}{n/g}\right\rfloor
 \le c_{\min}(b)\le\lfloor jN\rfloor.
\]
If \(jN\) is an integer, both bounds equal \(jN\). In particular, if
\(q+1\mid n\), then
\[
 c_{\min}(b)=N\left\lfloor\frac{n+b-1}{N}\right\rfloor,\qquad
 \delta_{\min}(b)=2-b+N\left\lfloor\frac{n+b-1}{N}\right\rfloor.
\]
\end{theorem}
\begin{proof}
The integer \((n/g)\lfloor(n+b-1)/(n/g)\rfloor\) is a fixed point
below \(n+b\), giving the lower bound. For any integer \(i=jN+u\)
with \(0<u<N\), the identity \(-qi=jN-qu-jn\) holds even when
\(jN\) is nonintegral. Hence
\[
 (-qi)\bmod n=\begin{cases}
 jN-qu<jN,&qu\le jN,\\
 n+jN-qu>(j+1)N,&qu>jN.
 \end{cases}
\]
Thus no orbit lies entirely in \((jN,(j+1)N)\), and
\[
 \max P<n+b\le(j+1)N\ \Longrightarrow\ \min P\le jN.
\]
If \(jN\) is integral, its singleton orbit attains the upper bound.
If \(q+1\mid n\), all \(jN\) are integral and
\(j=\lfloor(n+b-1)/N\rfloor\).
\end{proof}

\section{Conclusion}\label{sec:conclusion}

We have characterized \(\ell\)-Galois self-orthogonal BCH codes through
their defining sets and designed distances. In particular,
Theorems~\ref{thm:primitive-Galois-parameters} and
\ref{thm:primitive-Hermitian-Galois-parameters} provide two families of
primitive \(\ell\)-Galois self-orthogonal BCH codes with \(b=-\kappa\),
together with their dimensions and BCH distance lower bounds. For the second family, the bound increases
from \(\delta\) to \(\delta+\eta+1\) when \(\kappa=q-\eta-1\). We have also addressed the two research problems of
\cite{dong2026}.
For Research Problem~1, Theorem~\ref{thm:spectral-dimension} gives the
exact dimension of the primitive Euclidean self-orthogonal BCH code
for \(p=2\) and odd \(m\ge3\):
\[
 k_m=\lambda_1^m+\lambda_2^m+\lambda_3^m-1,
\]
where \(h=q/2+1\) and the \(\lambda_i\) are the three distinct real roots of
\(X^3-(h-1)X^2-hX+1\). We also derived a third-order dimension recurrence
using Vieta's formulas.

For Research Problem~2, Theorem~\ref{thm:projective-extrema} gives a
necessary and sufficient condition for Hermitian self-orthogonality
for arbitrary \(b\) and lengths coprime to \(q\). In particular, for
\(n=(q+1)N\), \(-n+2\le b\le0\) and \(2\le\delta\le n\), Corollary~\ref{cor:general-length-floor}
gives the explicit condition
\[
 \delta\ge 2-b+N\left\lfloor\frac{n+b-1}{N}\right\rfloor.
\]
Theorem~\ref{thm:deep-anchors} provides bounds and further exact cases
for general lengths.

Table~\ref{tab:good-codes} lists selected BCH codes illustrating the general
Galois criterion and the parameter results. For each code, the $\ell$
column lists all orders $0\le\ell<s$ for which
$T\cup T^{-p^{s-\ell}}=\Z_n$, and $k=n-|T|$.
For each entry, the longest cyclic run in \(T\) gives the lower
bound \(d\) by the BCH bound, and the minimum distance was verified
computationally. The labels ``Optimal by Griesmer bound'' and ``Optimal by
Singleton bound'' indicate that the distance attains the corresponding upper bound.
The label ``Best known by \cite{grassl}'' means that the distance meets the current lower bound
recorded in Grassl's code tables~\cite{grassl}, without asserting optimality. The label
``Optimal by \cite{grassl}'' means that it meets both the lower and upper bounds
recorded there.

\begin{table}[H]
\centering
\small
\caption{Selected Galois self-orthogonal BCH codes $\C(q,n,\delta,b)$.}
\label{tab:good-codes}
\begin{tabular}{@{}rrrrcll@{}}
\toprule
$q$ & $n$ & $\delta$ & $b$ & $\ell$ & Parameters $[n,k,d]_q$ & Optimality \\
\midrule
2 & 7 & 3 & 0 & $0$ & $[7,3,4]_2$ & Optimal by Griesmer bound \\
2 & 31 & 7 & 0 & $0$ & $[31,15,8]_2$ & Optimal by \cite{grassl} \\
2 & 31 & 9 & 0 & $0$ & $[31,10,12]_2$ & Optimal by Griesmer bound \\
4 & 63 & 24 & 0 & $0$ & $[63,22,24]_4$ & Best known by \cite{grassl} \\
4 & 63 & 44 & $-20$ & $0$ & $[63,4,47]_4$ & Optimal by Griesmer bound \\
4 & 85 & 58 & $-56$ & $0,1$ & $[85,4,64]_4$ & Optimal by Griesmer bound \\
4 & 85 & 35 & $-16$ & $1$ & $[85,6,60]_4$ & Optimal by \cite{grassl} \\
8 & 63 & 47 & $-27$ & $1,2$ & $[63,7,47]_8$ & Best known by \cite{grassl} \\
8 & 63 & 43 & $-20$ & $1,2$ & $[63,4,54]_8$ & Optimal by Griesmer bound \\
9 & 91 & 58 & $-56$ & $0,1$ & $[91,3,81]_9$ & Optimal by Griesmer bound \\
16 & 17 & 7 & $-5$ & $1,3$ & $[17,6,12]_{16}$ & Optimal by Singleton bound \\
64 & 9 & 7 & $-2$ & $2,4$ & $[9,3,7]_{64}$ & Optimal by Singleton bound \\
243 & 61 & 28 & 0 & $2,3$ & $[61,8,54]_{243}$ & Optimal by Singleton bound \\
256 & 17 & 13 & $-4$ & $3,5$ & $[17,5,13]_{256}$ & Optimal by Singleton bound \\
\bottomrule
\end{tabular}
\end{table}

\end{document}